\documentclass[aps, twocolumn, prd, 10pt, showpacs, showkeys, preprintnumbers, superscriptaddress, nofootinbib, floatfix]{revtex4-2}
\usepackage{bbm}
\usepackage{url}
\usepackage{amsmath}
\usepackage{amssymb}

\usepackage{mathabx}
\usepackage{amsfonts}
\usepackage{braket}
\usepackage{mathrsfs}
\usepackage{graphicx}
\usepackage{multirow}
\usepackage[11pt]{moresize}
\usepackage[normalem]{ulem}
\usepackage[dvipsnames]{xcolor}
\usepackage{orcidlink}
\usepackage{relsize}
\usepackage{placeins}
\usepackage{hyperref}
\hypersetup
{
	unicode    = false,     
	colorlinks = true,      
	linkcolor  = red,       
	citecolor  = blue,      
	filecolor  = black,     
	urlcolor   = blue,      
}

\begin{document}

\title{Neutrino Signatures of Stochastic Density Fluctuations in the Sun}

\author{${}^{\orcidlink{0009-0009-8505-2339}}$Soham Sahasrabuddhe}
\email{sohams@iitb.ac.in}
\affiliation{Department of Physics, Indian Institute of Technology Bombay, Powai, Mumbai 400076, India}

\author{${}^{\orcidlink{0000-0001-6719-7723}}$Sadashiv Sahoo}
\email{sadashiv@iitb.ac.in}
\affiliation{Department of Physics, Indian Institute of Technology Bombay, Powai, Mumbai 400076, India}

\author{${}^{\orcidlink{0000-0001-7948-4332}}$Manibrata Sen}
\email{manibrata@iitb.ac.in}
\affiliation{Department of Physics, Indian Institute of Technology Bombay, Powai, Mumbai 400076, India}

\date{\today}

\begin{abstract}
Solar neutrinos provide a sensitive probe of the solar interior through their flavor evolution in matter. We investigate the impact of stochastic solar-density fluctuations on neutrino flavor conversion by modeling the fractional electron-density perturbations as a delta-correlated Gaussian white-noise field with root-mean-square amplitude $\beta$. The ensemble-averaged neutrino evolution is described using the Redfield formalism, which captures the damping of flavor coherence induced by the fluctuating matter potential. We evaluate the resulting modifications to the electron-neutrino survival probability and perform a statistical analysis using simulated Asimov datasets for SNO, SK-IV, Borexino, JUNO, DUNE, and DLS. For fluctuations extending from the solar core, the projected 
95\% C.L. sensitivities, for a benchmark correlation length of $\tau=1~\mathrm{km}$, correspond to upper bounds on $\beta$ of $0.094$, $0.041$, 
$0.054$, $0.038$, and 
$0.101$ for SNO, SK-IV, JUNO, DUNE, and DLS, 
respectively. The combined analysis improves the sensitivity to $\beta<0.031$, while Borexino does not individually reach the 95\% C.L. threshold. We further investigate the impact of the fluctuation onset radius and find that the combined sensitivity weakens to 
$\beta<0.123$ for an onset radius of 
$r_0=0.2R_\odot$, at the same benchmark correlation length. These results demonstrate the potential of solar-neutrino measurements to probe density fluctuations in the deep solar interior, providing a complementary approach to conventional helioseismology.
\end{abstract}

\keywords{Solar neutrinos, Neutrino oscillations, MSW effect, Stochastic density fluctuations}
\maketitle

\section{Introduction}
\label{sec:intro}
Solar neutrinos are produced through a chain of thermonuclear fusion reactions occurring inside the solar core. These are electron-type neutrinos ($\nu_e$) that propagate through the solar medium with weak interaction only and preserve direct information about the thermodynamic conditions and nuclear processes in the deep solar interior, making them sensitive probes of solar structure and evolution. Decades of solar-neutrino studies have convincingly established neutrino flavor transitions during propagation through the solar medium, followed by vacuum propagation before reaching the Earth.

The Super-Kamiokande (SK)~\cite{Super-Kamiokande:1998oic, Super-Kamiokande:2001bfk, Super-Kamiokande:2001ljr, Super-Kamiokande:2002ujc, Super-Kamiokande:2003yed, Super-Kamiokande:2005wtt, Super-Kamiokande:2008ecj, Super-Kamiokande:2010tar} and Sudbury Neutrino Observatory (SNO)~\cite{SNO:2001kpb, SNO:2002hgz, SNO:2002tuh, SNO:2003bmh, SNO:2005oxr, SNO:2006odc, SNO:2008gqy, SNO:2011hxd} measured the high-energy solar neutrinos, dominated by the ${}^{8}\mathrm{B}$ component, while the ${}^{37}\mathrm{Cl}$ experiment~\cite{Cleveland:1998nv} provided sensitivity to intermediate-energy neutrinos from the ${}^{7}\mathrm{Be}$ and $pep$ sources and the CNO cycle. The ${}^{71}\mathrm{Ga}$-based experiments like Soviet-American Gallium Experiment (SAGE)~\cite{SAGE:2002fps}, Gallium Experiment (GALLEX)~\cite{GALLEX:1998kcz, Kaether:2010ag}, and Gallium Neutrino Observatory (GNO)~\cite{GNO:2000avz} further extended the sensitivity toward lower-energy solar neutrinos. Collectively, these measurements have confirmed the solar-neutrino flux predictions of the Standard Solar Model (SSM)~\cite{Bahcall:2000nu, Bahcall:2004mq, Bahcall:2004pz} over a broad neutrino-energy range.
Along with solar neutrino observations, results from reactor~\cite{Eguchi:2002dm, Araki:2004mb, An:2012eh, Ahn:2012nd, KamLAND:2013rgu, RENO:2018dro, DayaBay:2018yms, DoubleChooz:2019qbj}, atmospheric~\cite{Achar:1965ova, Fukuda:1998mi, Ashie2004, IceCube:2014flw, Super-Kamiokande:2017yvm}, and accelerator~\cite{K2K:2004iot, Adamson:2008zt, MINOS:2013xrl, MINOS:2013utc, T2K:2019bcf, NOvA:2019cyt} neutrino oscillation experiments have established neutrino flavor conversion across diverse sources and energy scales. Solar neutrinos can also provide an excellent way to probe various beyond the Standard Model scenarios, such as sterile neutrino searches~\cite{Bahcall:1998jt, Abazajian:2012ys}, neutrino decays~\cite{deGouvea:2023jxn}, non-standard neutrino interactions~\cite{Dighe:2026mxk}, Lorentz Violation scenarios~\cite{Kostelecky:2008ts, sahoo:2021dit, Sahoo:2022nbu} and non-unitary neutrino mixing~\cite{Antusch:2006vwa, Sahoo:2023mpj}.

The precision measurements of neutrino oscillation parameters, particularly $\theta_{12}$ and $\Delta m^2_{21}$ in the solar sector~\cite{KamLAND:2008dgz, aharmim:2011vm, esteban:2020cvm}, have established a well-constrained framework for describing solar neutrino flavor evolution through the Mikheyev-Smirnov-Wolfenstein (MSW) effect ~\cite{Wolfenstein:1977ue, Mikheyev:1985zog, Mikheev:1986wj}. As these neutrinos propagate through the Sun, their flavor evolution is governed by the matter potential, which is proportional to the local electron density and modifies the energy dependence of the electron-neutrino survival probability. With the vacuum oscillation parameters $\theta_{12}$ and $\Delta m^2_{21}$ well constrained, precise measurements of the solar-neutrino energy spectrum can therefore provide a sensitive probe of the electron-density profile in the solar interior.

Using such precision solar-neutrino measurements, it is possible to probe deviations from the smooth electron-density profile predicted by the SSM. Small-scale density fluctuations in the solar interior can modify the matter potential experienced by neutrinos and, consequently, their flavor evolution, leaving characteristic imprints on the energy dependence of the electron-neutrino survival probability~\cite{Loreti:1994ry, Balantekin:1996pp, Nunokawa:1996qu, Burgess:1996mz, Nunokawa:1997dp, Bamert:1997jj, TorrenteLujan:1998ddy, Bykov:2000ze, Burgess:2002we}. Such fluctuations may be generated by dynamical processes in the solar radiative interior, including gravity-mode (g-mode) oscillations and magnetohydrodynamic phenomena~\cite{Kumar:1995gq, Burgess:2002we, Dzhalilov:1998np}. 

The effects of matter fluctuations on neutrino flavor evolution were first studied using a stochastic white-noise description of the density fluctuations~\cite{Balantekin:1996pp}, followed by analyses of solar-neutrino and  Kamioka Liquid-scintillator Anti-Neutrino Detector (KamLAND) data that constrained the fractional fluctuation amplitude to the few-per-cent level~\cite{Balantekin:2003dc, Balantekin:2003qm}. Since helioseismology~\cite{ChristensenDalsgaard:2002zu} has limited sensitivity to sufficiently short-scale structures, solar neutrinos provide a complementary probe of density fluctuations in the deep solar interior through their impact on matter-induced flavor conversion. More recently, statistical data-assimilation methods have been used to estimate matter-density fluctuation amplitudes in solar and core-collapse supernova models from neutrino flavor evolution~\cite{Laber-Smith:2026sqi}.

In this work, we investigate the effects of stochastic solar matter-density fluctuations on neutrino flavor evolution and detection. We model these fluctuations as delta-correlated Gaussian white noise and study their impact on the electron-neutrino survival probability within a two-neutrino framework. The strength of the fluctuations is effectively parameterized by a positive scalar quantity denoted as $\eta$, and the sensitivity to this parameter is evaluated relative to the SSM prediction that corresponds to the absence of density fluctuations. We examine how nonzero values of $\eta$ can alter the solar neutrino oscillation probabilities, and compute the resulting event rates in six Earth-based detectors. We then perform a Gaussian $\chi^2$ analysis to obtain the projected 95\% C.L. sensitivities to $\eta$ for various experiments.

This article is organized as follows. In Section~\ref{sec:smdf}, we briefly describe the model via which solar matter-density fluctuations can be incorporated into the two-neutrino oscillation framework. Section~\ref{sec:osc} presents the calculation of the electron-neutrino survival probability in the presence of these fluctuations. In Section~\ref{sec:DetPhys}, we briefly outline the six experimental configurations considered in this work, and discuss the effect of solar matter-density fluctuations on the event-rate distributions observed in those detectors. The statistical methodology used to derive the sensitivities is presented in Section~\ref{sec:method}, followed by our concluding remarks in Section~\ref{sec:concl}.

\section{Solar matter density fluctuation}
\label{sec:smdf}
While the SSM provides a well-defined mean electron-density profile, the solar interior is a dynamical medium in which density perturbations can arise from several physical processes. The radiative interior is theoretically expected to support gravity ($g$)-mode oscillations, which have been actively searched for through helioseismic observations, while acoustic pressure ($p$)-modes provide a well-established probe of the solar interior~\cite{Ulrich:1970, Garcia:2007kx, ChristensenDalsgaard:2002zu}.
Furthermore, the turbulence in the solar matter-densities may occur due to transitions between the differentially rotating convection zone and the more rigidly rotating radiative interior~\cite{Spiegel:1992}.

Such density perturbations can modify the local electron density and, in turn, the matter potential experienced by propagating neutrinos. Their impact on flavor evolution depends on the amplitude, spatial scale, and correlation properties of the density fluctuations, with stochastic perturbations potentially leading to an effective loss of coherence after ensemble averaging~\cite{Balantekin:1996pp, Burgess:1996mz}. This provides a basis for studying solar-neutrino propagation in a fluctuating matter background and exploring the sensitivity of neutrino flavor evolution to density structures that are difficult to access through conventional helioseismology.

Solar gravity $g$-modes are expected to oscillate at very low frequencies, with periods ranging from several hours to about a day, and observations have provided evidence for their characteristic asymptotic period spacing~\cite{Garcia:2007kx, Fossat:2018, Awasthi:2026juj}. In contrast, ultra-relativistic solar neutrinos traverse the solar radius in about $2.3$ seconds and require approximately $8.3$ minutes to reach the Earth. The neutrino propagation timescale is therefore many orders of magnitude shorter than the characteristic timescale of these solar oscillations, allowing the temporal evolution of the solar density perturbations to be neglected during neutrino propagation.

Although the solar density can be regarded as static during the propagation of an individual neutrino, solar-neutrino experiments accumulate events over timescales much longer than the characteristic periods of the perturbing solar modes. 
Hence, we describe the solar density fluctuations as a stochastic process and employ an ensemble-averaged density-matrix formalism to study their effects on the neutrino evolutions propagating through matter~\cite{Loreti:1994ry}. Parametrizing the stochastic density fluctuations into an analytical form of delta-correlated Gaussian white noise essentially helps in investigating realistic spatially correlated density fluctuations in a bias-free manner~\cite{Balantekin:1996pp}.

\subsection{Fluctuations of the electron number densities}
\label{sec:white-noise}
In this work, we consider stochastic solar density fluctuations as perturbations superimposed on the smooth electron-density profile, $\widebar{N}_e(r)$, predicted by the SSM~\cite{Bahcall:2004pz}. The total electron density can be parameterized as:
\begin{align}
	N_e(r) = \big[1+\beta F(r)\big]\widebar{N}_e(r),
    \label{eq:density}
\end{align}
where $F(r)$ denotes a dimensionless zero-mean stochastic field, i.e., $\langle F(r)\rangle = 0$ and $\beta$ sets the amplitude of fractional density fluctuations~\cite{Loreti:1994ry,Balantekin:1996pp}. Throughout this work, the notation $\langle\cdots\rangle$ denotes an ensemble average over different realizations of the stochastic field $F(r)$. The corresponding fractional density perturbation can be expressed as:
\begin{align}
	\frac{\delta N_e(r)}{\widebar{N}_e(r)} &= \beta F(r).
\end{align}
For a suitably normalized stochastic field $F(r)$, the variance at a given radial position can be taken to be unity, i.e., $\langle F^2(r)\rangle=1$. 
Under this normalization, the fluctuation amplitude $\beta$ directly characterizes the root-mean-squared fractional variation in the electron density, such that
\begin{align}
	\beta^2 &\;=\; \left\langle	\left(\frac{\delta N_e(r)}{\widebar{N}_e(r)}	\right)^2\right\rangle.
\end{align}
Thus, $\beta$ serves as a dimensionless measure of the strength of the stochastic density fluctuations. The resulting Hamiltonian can be written as:
\begin{align}
	\mathcal{H}(r) &= \mathcal{H}_0(r) + \lambda(r)\,\sigma_z,
	\label{eq:P1}
\end{align}
where $\mathcal{H}_0(r)$ is the standard Hamiltonian for the smooth density profile, and $\sigma_z$ is one of the Pauli matrices that couples the density fluctuations to the neutrino flavor states (see Sec.~\ref{sec:osc} for more detail). The coupling coefficient ($\lambda$) can be defined as~\cite{Loreti:1994ry, Balantekin:1996pp, Balantekin:2003qm}:
\begin{align}
	\lambda(r) &= \frac{G_F}{\sqrt{2}}\, \beta\,\widebar{N}_e(r)\, F(r).\label{eq:P2}
\end{align}
where the stochastic field $F(r)$ is modeled as a zero-mean, stationary Gaussian random process satisfying the following correlation properties:
\begin{align}
	\langle F(r)\rangle &= 0,\label{eq:num0} \\
	\langle F(r_1)F(r_2)\rangle &= f(r_1-r_2)\label{eq:num1}.
\end{align}
The two-point correlation function determines higher-order moments. In particular,
\begin{align}
	\langle F_1F_2F_3F_4\rangle &= f_{12}\, f_{34} + f_{13}\, f_{24} + f_{14}\, f_{23},
	\label{eq:num1.1}
\end{align}
where $f_{ij}\equiv f(r_i-r_j)$. For sufficiently short correlation lengths, the stochastic field can be approximated by delta-correlated Gaussian white noise. In the spatial description relevant for neutrino propagation,
\begin{align}
	f(r_1-r_2) &= 2\tau \delta(r_1-r_2),
	\label{eq:num3}
\end{align}
where $\tau$ characterizes the integrated correlation length of the fluctuations. 

\section{Oscillation Dynamics}
\label{sec:osc}
\subsection{Equation of motion for two-neutrino mixing}
We consider an effective two-flavor neutrino propagation in the flavor-basis $(\nu_e,\nu_{\mu,\,\tau})$, where $\nu_{\mu,\,\tau}$ can be denoted as a linear combination of $\nu_\mu$ and $\nu_\tau$ appropriate for solar neutrino oscillations. The propagation Hamiltonian can be expressed in the flavor basis as:
\begin{align}
	\mathcal{H} & = 
	\begin{pmatrix}
		c_{12}&s_{12}\\
		-s_{12}&c_{12}
	\end{pmatrix}\frac{1}{2E}
	\begin{pmatrix}
		0&0\\
		0&\Delta m^2_{21}
	\end{pmatrix}
	\begin{pmatrix}
		c_{12}&-s_{12}\\
		s_{12}&c_{12}
	\end{pmatrix}\nonumber\\
	&\hspace{1.35cm}\;+\; \sqrt{2}G_F\left(1+\beta F(r)\right)\widebar{N}_e(r)
	\begin{pmatrix}
		1&0\\
		0&0
	\end{pmatrix}
	\label{eq:H1}
\end{align}
\noindent
The quantities $c_{12}\,\left(s_{12}\right)\equiv \cos\theta_{12}\,\left(\sin\theta_{12}\right)$, where $\theta_{12}$ and $\Delta m^2_{21}$ refer to the solar mixing angle and the solar mass-squared splitting, and  $G_F$ is the Fermi constant. The above equation can be further simplified in terms of Pauli matrices as:
\begin{align}
	\mathcal{H} &= \frac{\Delta m^2_{21}}{4E}\big(\sin2\theta_{12}\,\sigma_x - \cos2\theta_{12}\,\sigma_z\big)\nonumber \\
	&\hspace{1cm}+\;\frac{1}{\sqrt{2}}G_F\left[1+\beta F(r)\right]\widebar{N}_e(r)\,\sigma_z.
	\label{eq:H2}
\end{align}
The term proportional to $\sigma_z$ produces the diagonal splitting in the flavor basis, while the term proportional to $\sigma_x$ produces the off-diagonal mixing responsible for the flavor conversion.

In the absence of fluctuations ($\beta=0$), neutrino propagation is governed by the standard MSW Hamiltonian corresponding to the smooth solar electron-density profile. However, when $\beta\neq 0$, the matter potential becomes stochastic, and different realizations of the fluctuating electron-density profile generally lead to different neutrino flavor evolutions. Consequently, rather than considering individual realizations independently, we use an ensemble-averaged density-matrix formalism to describe the evolution of neutrino flavor probabilities in the presence of stochastic matter-density fluctuations. 

Within the effective two-flavor approximation, the neutrino state corresponding to a given realization of the stochastic field can be expressed as:
	\begin{equation}
		\ket{\psi(r)}
		= \psi_e(r)\ket{\nu_e}
		+ \psi_{\mu, \tau}(r)\ket{\nu_{\mu, \tau}},
	\end{equation}
	where $\ket{\nu_e}$ and $\ket{\nu_{\mu,\,\tau}}$ represent the corresponding orthonormal electron and non-electron flavor ($\nu_{\mu,\tau}$) eigenstates. The quantities $\psi_e(r)$ and $\psi_{\mu,\tau}(r)$ are the corresponding flavor-state amplitudes for that particular realization of the stochastic matter profile. Henceforth, the corresponding density matrix can be expressed as:
	\begin{equation}
		\rho(r)\equiv\ket{\psi(r)}\bra{\psi(r)} =
		\begin{pmatrix}
			|\psi_e(r)|^2 & \psi_e(r)\psi_{\mu,\,\tau}^*(r)\\
			\psi_{\mu,\,\tau}(r)\psi_e^*(r) & |\psi_{\mu,\,\tau}(r)|^2
		\end{pmatrix}.
	\end{equation}
Since the construction of the Hamiltonian is Hermitian for each realization of the stochastic field, the evolution remains unitary along an individual neutrino trajectory, preserving the trace of the density matrix. The ensemble-averaged density matrix, $\langle\rho(r)\rangle$, therefore provides the appropriate statistical description of flavor evolution over different realizations, in a stochastically fluctuating matter profile. Now, under any realization of the stochastic field, the density matrix obeys the von Neumann equation,
 \begin{align}
	\frac{d\rho(r)}{dr} & = -i\,\big[\mathcal{H}(r),\rho(r)\big]\,.
	\label{app:vonNeumann}
 \end{align}

In the interaction picture, the unperturbed 
evolution operator can be defined, using $\mathcal{H}_0(r)$, as
\begin{align}
	U_0(r,r_0)
	&=
	\widehat{\mathcal{R}}_r
	\exp\left[
	-i\int_{r_0}^{r}dr'\,\mathcal{H}_0(r')
	\right],
\end{align}
where $\widehat{\mathcal{R}}_r$ denotes radial ordering and $U_0(r_0,r_0)=\mathbb{I}$.
The interaction pictures of the density matrix and the corresponding coupling operator can be expressed by
\begin{align}
	\rho_I(r)
	&=
	U_0^\dagger(r,r_0)\,\rho(r)\,U_0(r,r_0),
	\\
	\sigma_z^I(r)
	&=
	U_0^\dagger(r,r_0)\,\sigma_z\,U_0(r,r_0).
\end{align}
Using this transformation, the above-mentioned von Neumann equation, Eq. \eqref{app:vonNeumann}, for any stochastic realization reduces to
\begin{align}
	\frac{d\rho_I(r)}{dr}
	&=
	-i\lambda(r)
	\left[\sigma_z^I(r),\rho_I(r)\right].
	\label{eq:vonRho}
\end{align}

A generalized perturbative solution of Eq.~\eqref{eq:vonRho} can be constructed through a Dyson series.
Recalling the statistical properties of the stochastic field established in Eqs.~\eqref{eq:num0}--\eqref{eq:num1.1}, we evaluate the ensemble average of the density matrix as
		\begin{align}
			\langle\rho_I(r)\rangle &= \langle\rho_I(r_0)\rangle -i\int_{r_0}^{r}dr_1\,\braket{\lambda_1}\left[\sigma_{z,1}^I,\langle\rho_I(r_0)\rangle\right]
			\nonumber\\ 
			-\frac{1}{2}&\int_{r_0}^{r}dr_1	\int_{r_0}^{r}dr_2\, \braket{\lambda_1\lambda_2}\left[\sigma_{z,1}^I, \left[\sigma_{z,2}^I,\langle\rho_I(r_0)\rangle\right]\right] +\cdots
			\label{eq:Dyson_rho}
		\end{align}
		where $\lambda_i=\lambda(r_i)$ and $\sigma_{z,i}^I=\sigma_z^I(r_i)$.
If we assume the coupling between the neutrino and the medium is sufficiently weak, the statistical properties of the fluctuating background remain effectively unchanged during neutrino propagation. Here, we can employ the Born approximation, in which correlations between the stochastic fluctuations and the neutrino density matrix are neglected. Thus, the ensemble average of the 3rd term in Eq.\eqref{eq:Dyson_rho} can be factorized as $\langle \lambda\, \lambda\, \rho_I \rangle \approx \langle \lambda\, \lambda \rangle\, \langle \rho_I \rangle$. The two-point correlation of the stochastic interaction becomes
\begin{align}
	\langle\lambda(r)\lambda(r')\rangle
	&=
	\frac{G_F^2}{2}\,
	\beta^2\,
	\widebar{N}_e(r)
	\widebar{N}_e(r')
	f(r-r').
	\label{eq:lambda_corr1}
\end{align}

From Eqs.~\eqref{eq:num0} and \eqref{eq:num1}, the Gaussian noise has zero mean, all odd moments vanish, while all even moments can be reduced to products of two-point correlations.

In the short-correlation regime, the ensemble-averaged density matrix and the interaction-picture coupling operator are assumed to vary negligibly over the correlation length of the stochastic field. Hence, approximating $\langle\rho_I(r')\rangle\simeq\langle\rho_I(r)\rangle$ and $\sigma_z^I(r')\simeq\sigma_z^I(r)$, and using the delta-correlated noise prescription (Eq.~\eqref{eq:num3}), the correlation contribution in Eq.~\eqref{eq:lambda_corr1} evaluates to
\begin{align}
	\langle\lambda^2(r)\rangle &=G_F^2\,\beta^2\,\widebar{N}^2_e(r)\,\tau
	\label{eq:lambda_corr2}
\end{align}

This gives
\begin{align}
	\frac{d}{dr}\langle\rho_I(r)\rangle	&=-D(r)	\left[
	\sigma_z^I(r),\left[\sigma_z^I(r),\langle\rho_I(r)\rangle\right]\right],
	\label{eq:redfield_I}\\
	D(r) &\equiv \frac{1}{2} \langle\lambda^2(r)\rangle = \frac{1}{2}\, G_F^2\,\eta\,\widebar{N}_e^2(r).\label{eq:redfield_I.0}
\end{align}
We employ a new parameter $\eta = \beta^2\tau$, which couples the amplitude of the fluctuations with the correlation lengths. We will find that all our results are sensitive to $\eta$ and the effects of $\beta$ and $\tau$ cannot be disentangled from neutrino data alone.

Now, transforming Eq.~\eqref{eq:redfield_I} into the Schr\"odinger picture, the obtained local density-matrix term ensemble-averaged over the stochastic field can be written as
	\begin{align}
		\frac{d}{dr}\langle\rho(r)\rangle
		&=-i\left[\mathcal{H}_0(r),\langle\rho(r)\rangle\right]-D(r)\left[\sigma_z,\left[\sigma_z,\langle\rho(r)\rangle\right]\right].
		\label{eq:redfield}
	\end{align}
This gives the Redfield equation~\cite{Redfield:1957} that describes two-flavor neutrino propagation in a stochastic matter background~\cite{Loreti:1994ry, Balantekin:1996pp}. The first term in the R.H.S. describes coherent flavor evolution under the smooth MSW Hamiltonian. In contrast, the second term represents the decoherence, or damping, of flavor evolution induced by stochastic matter-density fluctuations.

\subsection{Impact on neutrino survival probability}
\label{sec:osc1}
In an effective two-flavor neutrino framework, the ensemble-averaged density matrix can be expressed in the Bloch representation, and can be parameterized by the polarization vector $\vec{\mathcal{P}}=(\mathcal{P}_x,\mathcal{P}_y,\mathcal{P}_z)$, as
\begin{equation}
    \langle\rho(r)\rangle =\frac{1}{2} \left(I+\vec{\mathcal{P}}(r)\cdot\vec{\sigma}\right),
\end{equation}
 The components of the polarization vector are given by,
\begin{align}
	\mathcal{P}_x &= 2\,\mathrm{Re}\langle\psi_{\mu,\,\tau}^*\,\psi_e\rangle,\\
	\mathcal{P}_y &= 2\,\mathrm{Im}\langle\psi_{\mu,\,\tau}^*\,\psi_e\rangle, \\
    \mathcal{P}_z &= \langle |\psi_e|^2\rangle-\langle |\psi_{\mu,\,\tau}|^2\rangle.
\end{align}
In this representation, the electron-neutrino survival probability
is given by
\begin{equation}
    P\left(\nu_e \to \nu_e\right)(r)=\langle\rho_{ee}(r)\rangle
    =\frac{1+\mathcal{P}_z(r)}{2}.
    \label{eq:prob}
\end{equation}
Now, substituting the polarization-vector representation into Eq.~\eqref{eq:redfield}, the evolution equation can be written as~\cite{Balantekin:2003qm}
\begin{align}
	\frac{d}{dr}
	\begin{pmatrix}
		\mathcal{P}_x\\ \mathcal{P}_y\\ \mathcal{P}_z
	\end{pmatrix}
	&=
	-2
	\begin{pmatrix}
		2D(r) & -A(r) & 0\\
		A(r) & 2D(r) & -B \\
        0 & B & 0
	\end{pmatrix}
	\begin{pmatrix}
		\mathcal{P}_x\\ \mathcal{P}_y\\ \mathcal{P}_z
	\end{pmatrix}, \label{eq:num2}
\end{align}
where
\begin{align}
	A(r) &= \frac{\Delta m^2_{21}}{4E}
	\left[A_{\mathrm{CC}}(r)-\cos2\theta_{12}\right],\\
	B &= \frac{\Delta m^2_{21}}{4E}\sin2\theta_{12}.
\end{align}
Here, the dimensionless matter potential term (charged-current interactions) is defined by
\begin{equation}
	A_{\mathrm{CC}}(r) = \frac{2\sqrt{2} G_F E \widebar{N}_e(r)}{\Delta m^2_{21}}.
\end{equation}
 
Comparing the fluctuation frequency, $\omega_{\mathrm{c}}\simeq\tau^{-1}$, with the vacuum mixing frequency gives~\cite{Loreti:1994ry,Balantekin:1996pp} 
\begin{align}
	\tau\left(\mathrm{km}\right) &\ll 3.95\times10^{-4}\frac{E\left(\mathrm{MeV}\right)}{\sin2\theta_{12}\,\Delta m_{21}^2\left(\mathrm{eV}^2\right)}.
    \label{eq:correl0}
\end{align}
This relation sets the characteristic correlation-length scale for the white-noise approximation, requiring that the correlation length remain sufficiently short compared with the spatial scales governing neutrino flavor evolution. Using the current NuFIT~6.0 best-fit values~\cite{Esteban:2024eli}, $\sin^2\theta_{12}\,\simeq\, 0.308$ and $\Delta m^2_{21}\,\simeq 7.49\,\times\,10^{-5}\,\mathrm{eV}^2$, the above condition gives $\tau(\mathrm{km})\,\ll\,5.7 \times E(\mathrm{MeV})$. Thus, for instance, the characteristic correlation-length scale should be $\tau\ll6$ km for $E_\nu \simeq 1$ MeV, and $\tau\ll114$ km for $E_\nu \simeq 20$ MeV. However, neutrino oscillation is only sensitive to the parameter $\eta$, and any nonzero value of $\eta$ would determine the value of $\beta$ for a given characteristic correlation-length scale.

\section{Detector-wise Analysis}
\label{sec:DetPhys}
\begin{figure}[t]
	\centering
	\includegraphics[width=\columnwidth]{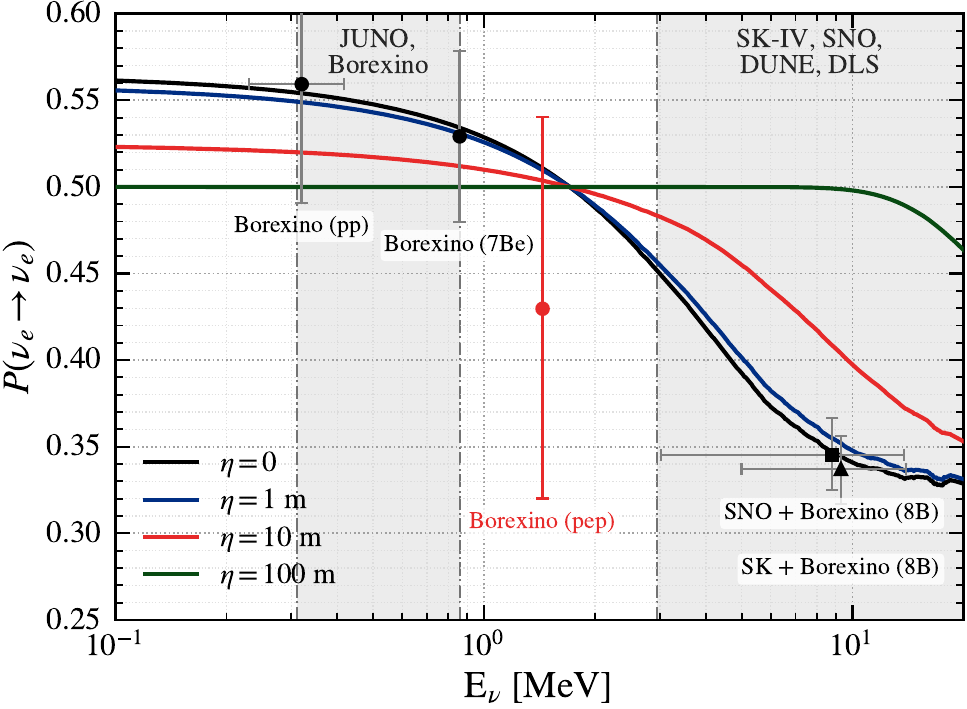}
	\caption{The survival probability $P\left(\nu_e \to \nu_e\right)$ of solar neutrino ($\nu_e$) as the function of neutrino energy $E_\nu$ for the representative values $\eta$. The colored lines represent the corresponding values of $\eta$. The data points (solid circular dots) are taken from the Borexino experiment~\cite{Borexino:2008dzn, Borexino:2014pcl}. The solid squares and triangles represent the data points from Borexino, along with SNO~\cite{SNO:2011hxd} and Super-Kamiokande~\cite{Super-Kamiokande:2023jbt}. }
	\label{fig:Pee1}
\end{figure}

To obtain the survival probability, we numerically solve the Redfield equation in its polarization-vector form, Eq.~\eqref{eq:num2}, using a slab
approximation for the solar density profile. The solar interior is divided into successive radial slabs, and the polarization vector is evolved through the profile using the corresponding parameter values. The resulting polarization vector
is then used to calculate the electron-neutrino survival probability according to Eq.~\eqref{eq:prob}.

Figure~\ref{fig:Pee1} illustrates the impact of white-noise fluctuations on the electron-neutrino survival probability, $P(\nu_e\rightarrow\nu_e)$, over a broad range of solar-neutrino energies. We show the results for four representative values of $\eta$. The black curve corresponds to the standard case without density fluctuations ($\eta=0$), while the blue, red, and green curves correspond to $\eta=1$, $10$, and $100~\mathrm{m}$, respectively. In general, all neutrino experiments targeting solar neutrino detection are typically sensitive to a characteristic correlation length scale ($\tau$) well below $\sim$ 100 km; for details, see Eq.~\eqref{eq:correl0}. In this case, we assume that the fluctuations extend throughout the solar interior, starting from the centre ($r_0/R_\odot \to 0$).

We find that the introduction of stochastic matter-density fluctuations modifies the energy dependence of the survival probability through the damping of flavor coherence. As the fluctuation strength increases, the survival probability is progressively driven towards $P\left(\nu_e \to \nu_e\right)=0.5$, corresponding to the complete decoherence limit in the two-flavor framework considered here. Consequently, at lower energies, where the standard MSW prediction lies above $0.5$, the survival probability decreases with increasing $\eta$. Conversely, at higher energies, where the standard prediction lies below $0.5$, the survival probability increases towards this saturated value ($0.5$). This behavior reduces the energy dependence of survival probability $P\left(\nu_e \to \nu_e\right)$, with the strongest fluctuations ($\eta=100~\mathrm{m}$) resulting in an almost flat $P\left(\nu_e \to \nu_e\right)$ around $0.5$ over most of the energy range shown.

The white noise in the electron number densities extends throughout the solar radial density profile adopted from the SSM. The two grey vertical bands correspond to a low-energy band accessible to Borexino~\cite{Borexino:2014akx} and Jiangmen Underground Neutrino Observatory (JUNO)~\cite{An:2015jdp}, and a high-energy band that is the operational region for the SNO~\cite{SNO:2001kpb, SNO:2002hgz, SNO:2002tuh, SNO:2003bmh, SNO:2005oxr, SNO:2006odc, SNO:2008gqy, SNO:2011hxd}, SK~\cite{Super-Kamiokande:1998oic, Super-Kamiokande:2001bfk, Super-Kamiokande:2001ljr, Super-Kamiokande:2002ujc, Super-Kamiokande:2003yed, Super-Kamiokande:2005wtt, Super-Kamiokande:2008ecj, Super-Kamiokande:2010tar} and the upcoming Deep Underground Neutrino Experiment (DUNE)~\cite{dune:2020lwj,dune:2020ypp} and Deuterated Liquid Scintillator (DLS)~\cite{Chauhan:2021snf}.

\begin{figure}[!t]
	\centering	\includegraphics[width=\columnwidth]{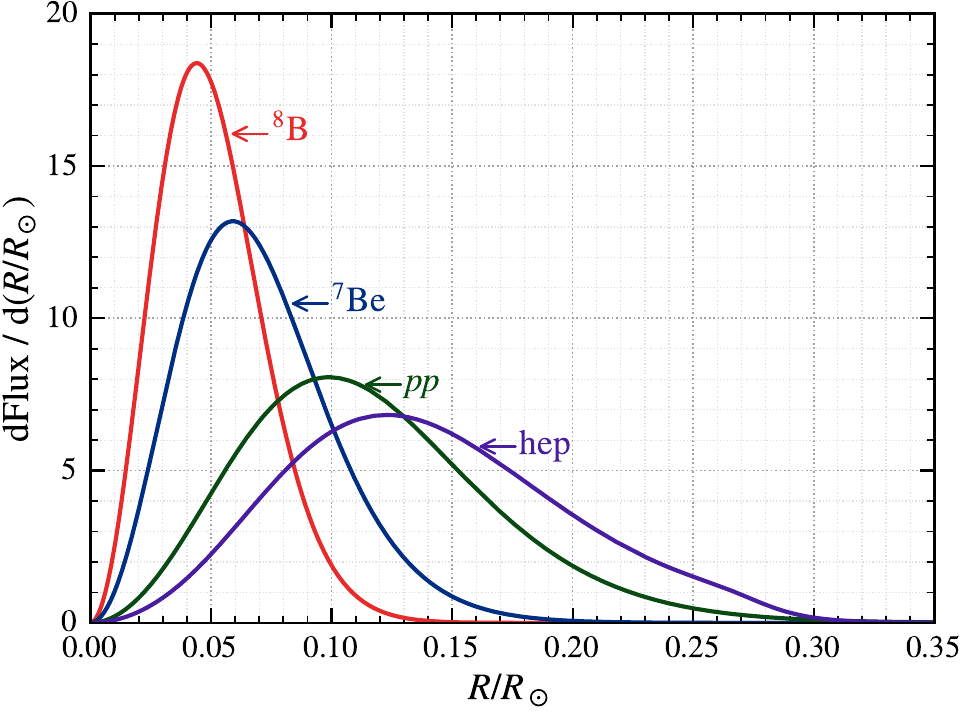}
	\caption{Radial distribution of solar neutrino production in the
    BS05(AGS,OP) standard solar model~\cite{Bahcall:2004pz}. Each curve shows
    $d\Phi/d(R/R_\odot)$, the fraction of a given flux produced per unit
    radius, normalised to unit area, for the $^8$B, $^7$Be, $pp$, and hep
    neutrinos. The distributions peak at $R/R_\odot \simeq 0.04$ ($^8$B), $0.06$ ($^7$Be), $0.10$ ($pp$) and $0.12$ (hep).
    }
	\label{fig:prod}
\end{figure}

The modification of $P(\nu_e\to\nu_e)$ also depends on the onset radius of the density fluctuations, $r_0$, which sets how far the fluctuating region overlaps with the region where flavor conversion takes place. As shown in Fig.~\ref{fig:prod}, the production of $pp$, $^7$Be, $^8$B and hep neutrinos is confined predominantly within $\sim 0.35\, R_\odot$; neutrinos therefore originate deep in the solar interior and propagate outwards through the declining electron-density profile. 

The fluctuations enter the Hamiltonian as a perturbation of the matter potential, Eq.~\eqref{eq:density}, so their effect on the flavor evolution is weighted by the square of the local electron density, as reflected in the damping coefficient. In the basis of instantaneous matter eigenstates, the operator $\sigma_z$ that couples to the stochastic density perturbation acquires an off-diagonal component proportional to $\sin 2\theta_m(r)$, where $\theta_m(r)$ is the effective mixing angle in matter. This component is maximal at the MSW resonance,
\begin{equation}
    n_e^{\rm res} = \frac{\Delta m_{21}^2 \cos 2\theta_{12}}{2\sqrt{2}\, G_F E},
    \label{eq: nres}
\end{equation}
where density fluctuations most efficiently induce transitions between the
instantaneous matter eigenstates, changing their relative populations and
hence the final survival probability. The sensitivity of the flavor
the combination of the local damping strength and the matter mixing thus sets evolution to fluctuations at a given radius.

\begin{figure}[!t]
	\centering
	\includegraphics[width=\columnwidth]{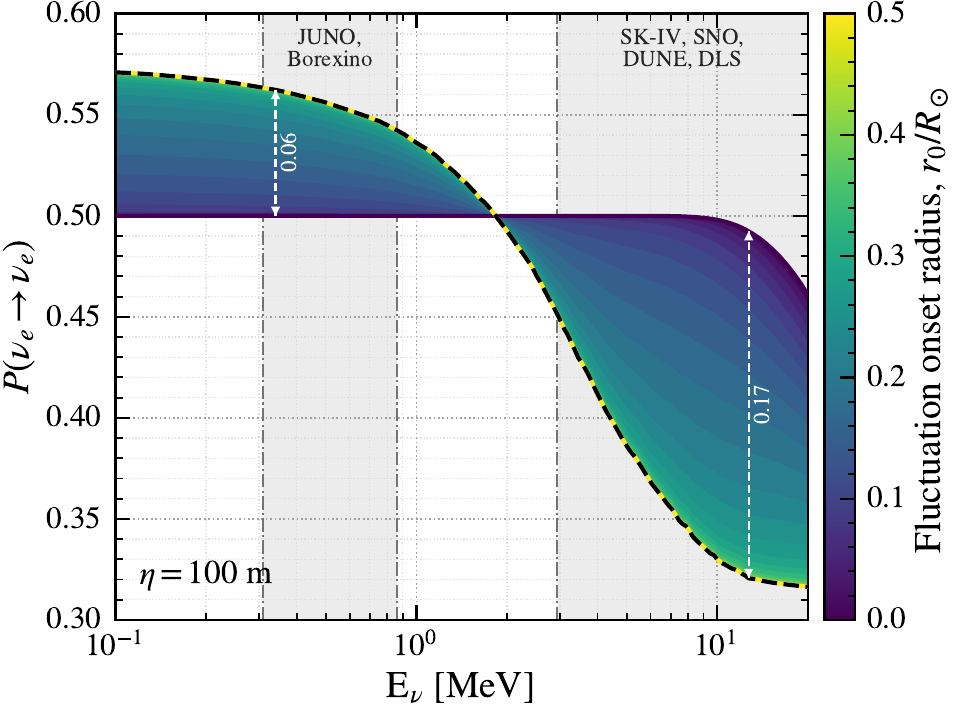}
	\caption{The survival probabilities $P\left(\nu_e \to \nu_e\right)$ of solar neutrino ($\nu_e$) as the function of neutrino energy $E_\nu$ for an illustrative value $\eta = 100$ m. The color-coded z-axis refers to values of $r_0/R_\odot$, from where the delta-correlated stochastic density function originates. The dashed line represents the SSM case, corresponding to the absence of any fluctuations.}
	\label{fig:peevsr}
\end{figure}

Figure~\ref{fig:peevsr} illustrates this dependence for $\eta = 100\,\mathrm{m}$, with the onset radius varied over $r_0/R_\odot \in [0, 0.5]$, as indicated by the color bar; the dashed line shows the prediction without fluctuations. The largest deviation occurs when the fluctuations extend down to the center of the Sun, $r_0 \to 0$. In this case, the survival probability in the low-energy band is reduced by $\Delta P \approx 0.06$, i.e.\ by $\sim 13\%$ relative to the no-fluctuation value. In contrast, in the high-energy band the change reaches $\Delta P \approx 0.17$ ($\sim 54\%$), as indicated by the white dashed arrows in Fig.~\ref{fig:peevsr}. As $r_0$ increases, the fluctuations are
switched off in the innermost, densest layers, where the damping is strongest. For $r_0 \gtrsim 0.4$--$0.5\, R_\odot$, the fluctuations act only in the outer, low-density layers, where the damping coefficient is strongly suppressed; their impact on the flavor evolution then becomes negligible and $P\left(\nu_e \to \nu_e\right)$ approaches the standard MSW prediction.

The onset radius also introduces a degeneracy with the fluctuation strength $\eta$: a larger $\eta$ can partly compensate for a later onset of the fluctuations. This follows from the dependence of the local damping coefficient on the combination $\eta\,\widebar{N}_e^2(r)$, together with the radial extent of the fluctuating region. Since $\widebar{N}_e$ falls steeply with radius, the value of $\eta$ required to produce a given distortion grows with $r_0$. The degeneracy is also energy dependent: higher-energy neutrinos undergo resonance at lower densities, i.e.\ at larger radii, and therefore retain sensitivity to fluctuations with larger onset radii.

In what follows, we assess the capabilities of some of the major (past, current, and upcoming) solar neutrino experiments SK-IV, SNO, Borexino, JUNO, DUNE, and DLS to probe the solar density fluctuations. We compute the expected event rates for individual detectors by incorporating neutrino-nucleus charged-current (CC) and neutrino-electron elastic scattering (ES) interaction channels.
We consider a simple benchmark scenario in which the solar-density fluctuations originate close to the center of the Sun, i.e., $r_0/R_\odot \to 0$. 

To simulate the neutrino event distributions, we use the solar-neutrino flux available on the IAS website (\url{http://www.sns.ias.edu/~jnb/}) and utilize this with an updated form of predictions~\cite{Vinyoles:2016djt, Borexino:2014pcl} throughout our analysis. These solar neutrino fluxes are provided in units of $\mathrm{cm}^{-2}\,\mathrm{s}^{-1}\,\mathrm{MeV}^{-1}$ for continuous sources, and $\mathrm{cm}^{-2}\,\mathrm{s}^{-1}$ for mono-energetic sources. In our calculation, we have ignored the Day-Night effect while calculating the oscillation probability.

\subsection{SNO (Phase-II)}
\label{dect:sno}
To begin with, we simulate solar neutrino event rates for the SNO Phase-II heavy-water and salt-mix detector using an exposure of $1.1$~kt-yr. To generate these events, we evaluate the CC cross-sections as a function of the true neutrino energy, adopting the values provided in Table~1 of~\cite{SNOcross}. Following event generation, we apply an energy resolution function to reconstruct the kinetic energy of the recoil electron produced via the $\nu_e$-$d$ CC interactions~\cite{SNO:2005oxr}. To accurately mimic the detector response from the real data analysis, we use:
\begin{align}
\mathcal{R}_{\mathrm{SNO}}\left(T, T_{\mathrm{eff}}\right) &= -0.131 + 0.383\,\sqrt{T} + 0.038\;T.
\end{align}
where the true and reconstructed kinetic energies, $T$ and $T_{\mathrm{eff}}$ respectively, are in MeV energy-scale. For the reconstructed kinetic energy, we consider the bin width to be $0.5$~MeV.
\begin{figure}[t]
	\centering
	\includegraphics[width=\columnwidth]{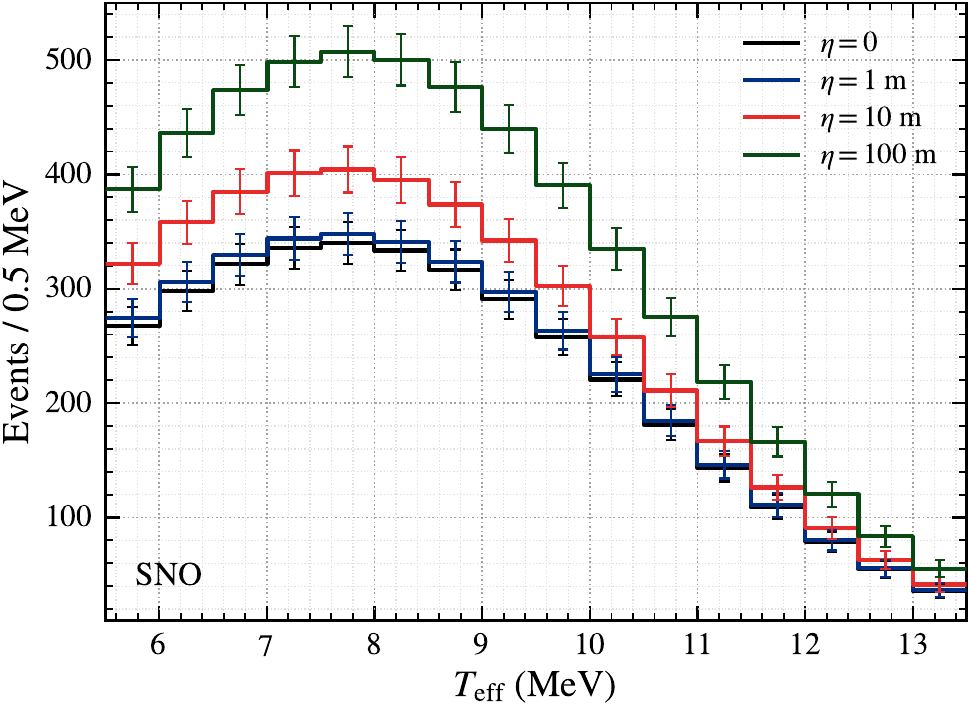}
	\caption{Expected neutrino event rates in SNO in the presence of solar density fluctuations with values of $\eta = 1,\;10$ and $100$ m, as a function of reconstructed electron energy deposited in the medium. The vertical error bars are the standard Poisson error. The case of no fluctuations is denoted by $\eta=0\,$m.}
	\label{fig:sno}
\end{figure}

Figure~\ref{fig:sno} shows how the presence of solar-density fluctuations can potentially alter the neutrino event rate observed at the SNO detector. The black histogram represents the case of no fluctuations $(\eta = 0)$, while the blue, red, and green histograms indicate the modified neutrino event rates for $\eta = (1,\,10,100)\,$m, respectively. For consistency, we ensure that the simulated events for $\eta = 0$ are consistent with the extracted CC data given in reference~\cite{SNO:2005oxr}. 

Since the dominant detection channel is the CC interaction, the event rate directly probes the electron-neutrino component of the incident solar flux. In the relevant high-energy region, we find that, as $\eta$ increases, the survival probability moves towards $1/2$, resulting in an enhancement of the electron-neutrino flux and consequently the reconstructed CC event rate. The effect is therefore reflected in an increase in event yield across the reconstructed energy spectrum.

\subsection{SK-IV}
\label{dect:SK-IV}
The next detector we consider is SK, and we perform a phenomenological simulation study using the SK Phase-IV detector responses. We consider the Phase-IV setup since it offers the largest exposure, improved calibration, and reduced systematics relative to its earlier phases.
\begin{figure}[t]
	\centering
	\includegraphics[width=\columnwidth]{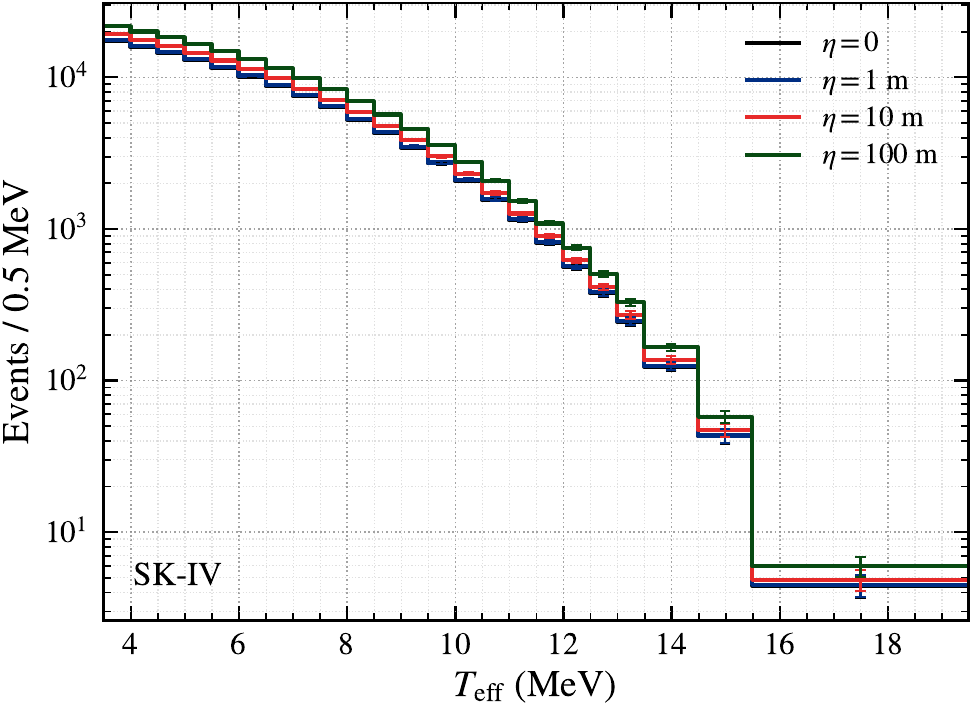}
	\caption{ Expected neutrino event rates in SK-IV in the presence of solar density fluctuations with values of $\eta = 1,\;10$ and $100$ m, as a function of reconstructed electron energy deposited in the medium. The vertical error bars are the standard Poisson error. The case of no fluctuations is denoted by $\eta=0\,$m.}
	\label{fig:skiv}
\end{figure}
The main detection channel for SK is the neutrino-electron elastic scattering. We estimate the event distribution using the binning scheme, exposure, and energy responses reported in the SK-IV collaboration~\cite{Abe2024}. The energy resolution function is parametrized as
\begin{align}
	\mathcal{R}_{\rm SK-IV}\left(T,\; T_{\rm eff}\right) &= -0.123 + 0.376\,\sqrt{T} + 0.035\,T,
\end{align}
to reconstruct the total recoil electron energy ($T_{\rm eff}$), as a function of the true recoil energy ($T$) for an exposure of $\sim183$~kt-yr. 

Figure~\ref {fig:skiv} demonstrates the effects of solar-density fluctuations as neutrino-event distributions for white-noise parameters of $\eta = 0,\,1,\;10$ and $100$ m. As in the case of SNO, the analysis is dominated by high-energy ${}^{8}\mathrm{B}$ and hep neutrinos. 
As expected, the fluctuations enhance the electron-neutrino component and increase the predicted event rates. However, unlike SNO, SK-IV primarily detects solar neutrinos through elastic scattering on electrons, which is also sensitive to the non-electron neutrino component, albeit with a smaller cross section. Consequently, the modification of the total event rate is less pronounced than in a CC channel.

\subsection{Borexino}
\label{dect:Borexino}
We consider low-energy solar neutrino events by performing a phenomenological simulation using Borexino Phase II - an organic liquid scintillator detector with a fiducial mass of 71.3~t and a live-time of 1291.51~days~\cite{Borexino:2018ohr}. We calculate the neutrino event rates by considering neutrino-electron ES with $pp$ and ${}^7$Be solar neutrino fluxes in the energy range of $200 - 800$ keV. The expected recoil-energy distributions are smeared using an effective energy-resolution function~\cite{Borexino:2017rsf, Borexino:2018ohr}:
\begin{align}
    \mathcal{R}_{\rm Borexino}\left(T,\; T_{\rm eff}\right) &= 0.05\sqrt{T}\,,
\end{align}
where $T$ and $T_{\rm eff}$ vary on the $\mathcal{O}(100)\,$keV energy scale.
We adopt a uniform binning scheme with an energy width of $25$ keV and express the event-rate distributions in terms of the reconstructed recoil energy, $T_{\rm eff}$.
\begin{figure}[t]
    \centering
    \includegraphics[width=\columnwidth]{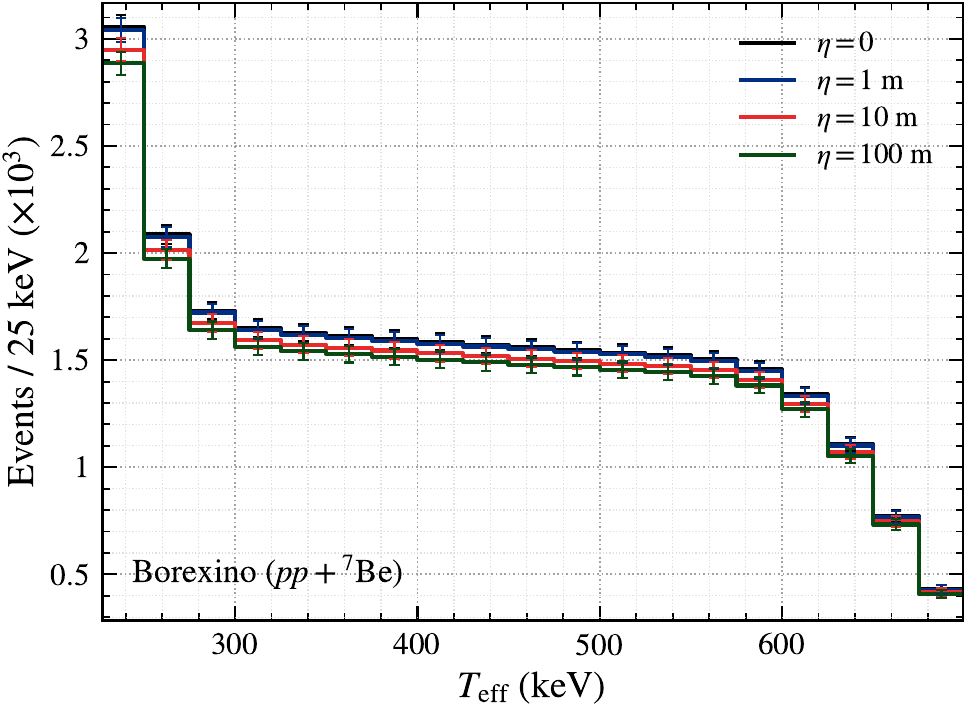}
    \caption{Simulated low-energy neutrino event rates from the $pp+{}^7$Be flux in Borexino Phase-II with solar density fluctuations, shown as a function of equivalent electron-recoil energy. The vertical error bars denote standard Poisson uncertainties for an exposure of $\sim 92$~kt-day or 252 ton-year.}
    \label{fig:borex}
\end{figure}

Figure~\ref{fig:borex} shows the expected low-energy event-rate
distributions for Borexino Phase-II. We show how the neutrino event distribution can be affected in the presence of solar density fluctuations, for four different values of $\eta\;=0,\;1,\;10,\;$ and $100$ m. Since $E_{\nu_e} < 1$ MeV for both pp and ${}^7{\rm Be}$ flux, the stochastic fluctuations drive the survival probability down towards $1/2$, resulting in a suppression of the electron-neutrino contribution and a corresponding reduction in the predicted electron scattering event rate. Since the electron scattering channel also receives contributions from non-electron neutrino flavors, the resulting change in the total event rate is relatively modest. Furthermore, as $P\left(\nu_e \to \nu_e\right)$ approaches its asymptotic value, the separation between the event-rate distributions for increasingly large values of $\eta$ becomes progressively smaller. This limits the extent to which Borexino can distinguish between different fluctuation strengths.
\subsection{JUNO}
\label{dect:JUNO}
We extend our analysis to JUNO, an ongoing next-generation low-energy neutrino detector which will provide high-precision measurements of low-energy solar neutrinos in the sub-MeV range. Based on recent calculations in~\cite{Franklin2023}, we compute the neutrino-electron ES with expected recoil-electron spectra in the presence of solar density fluctuations. The detector responses are assumed to be a Gaussian response function with an energy resolution of
\begin{equation}
	\mathcal{R}_{\rm JUNO}(T, T_{\rm eff}) = 0.03\,\sqrt{T}.
\end{equation}
where $T$ and $T_{\rm eff}$ are in hundreds of keV energy scale. At JUNO energies, the dominant solar neutrino contributions arise from the $pp$ spectrum and the mono-energetic $^7$Be lines. In addition to the signal, we include cosmogenic backgrounds arising primarily from the production of $^{11}$C and $^{10}$C, adopting the background spectra from publicly available JUNO collaboration data~\cite{An_2016}.

\begin{figure}[t]
	\centering
	\includegraphics[width=\linewidth]{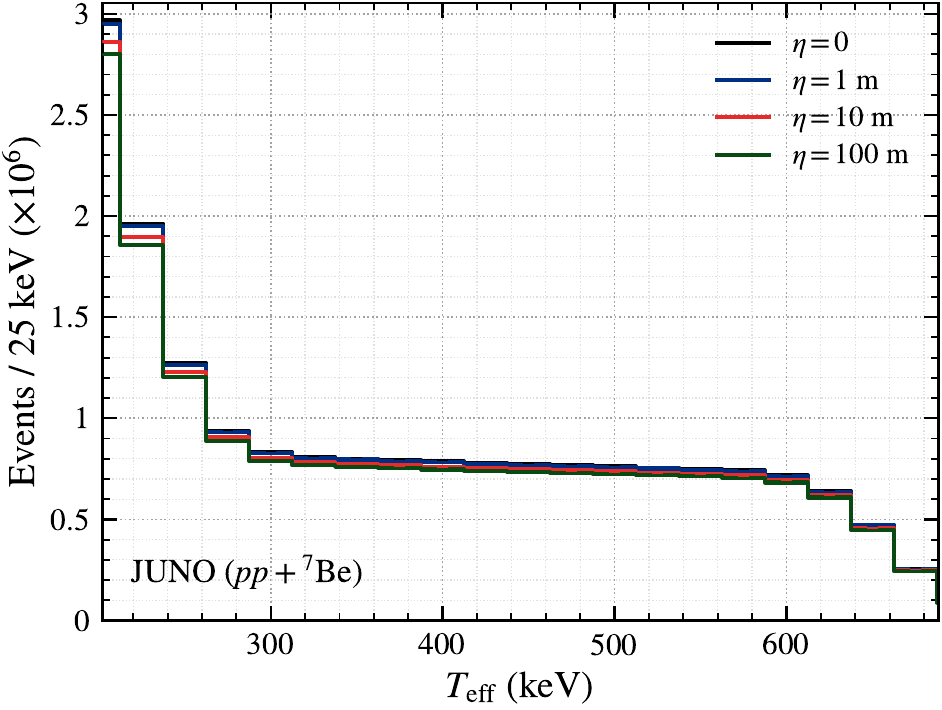}
	\caption{The simulated low-energy $ pp + {} ^7\text {Be} $ solar-neutrino event rates in the presence of solar density fluctuations as a function of ($T_{\rm eff}$), at 120 kt-yr exposure of JUNO.}
	\label{fig:juno}
\end{figure}

In Figure~\ref {fig:juno}, we simulate the effect of solar fluctuations on the $pp+{}^7 {\rm Be}$ neutrino events for an exposure of 120 kt-yr of JUNO. Since the relevant neutrino energies lie in the low-energy regime, the effect of density fluctuations is similar to that observed for Borexino, producing a suppression of the predicted electron scattering event rate. Although the fractional change in the event spectrum is relatively small, the substantially larger exposure and finer energy binning (of $25 \, \rm keV$) considered for JUNO provide more statistics to resolve these modifications. As a result, JUNO can probe smaller values of $\eta$ than Borexino, despite the similarity in their underlying neutrino-energy ranges and detection channels. A detailed statistical analysis follows in Sec.~\ref{sec:method}.
\subsection{DUNE}
\label{dect:DUNE}
DUNE is an upcoming next-generation neutrino detector comprising a near detector (ND) and a far detector (FD), separated by a baseline of about $1300$~km. For solar-neutrino detection, we consider the FD, with a fiducial mass of $40$~kt of liquid argon. In the relevant solar-neutrino energy range, DUNE is particularly sensitive to the $\nu_e$ component of the ${}^{8}$B and hep solar fluxes~\cite{Abi:2018dnh}. The dominant detection channel is the CC interaction on argon,
\begin{align}
\nu_e+{}^{40}{\rm Ar} & \to	{}^{40}{\rm K}^{*}\,+\,e^-,
\end{align}
which produces an electron together with de-excitation photons from the excited ${}^{40}{\rm K}^{*}$ nucleus. We simulate these interactions using the MARLEY event generator~\cite{Gardiner2018}, together with the neutrino-electron elastic-scattering channel.
\begin{figure}[t]
	\centering
	\includegraphics[width=\linewidth]{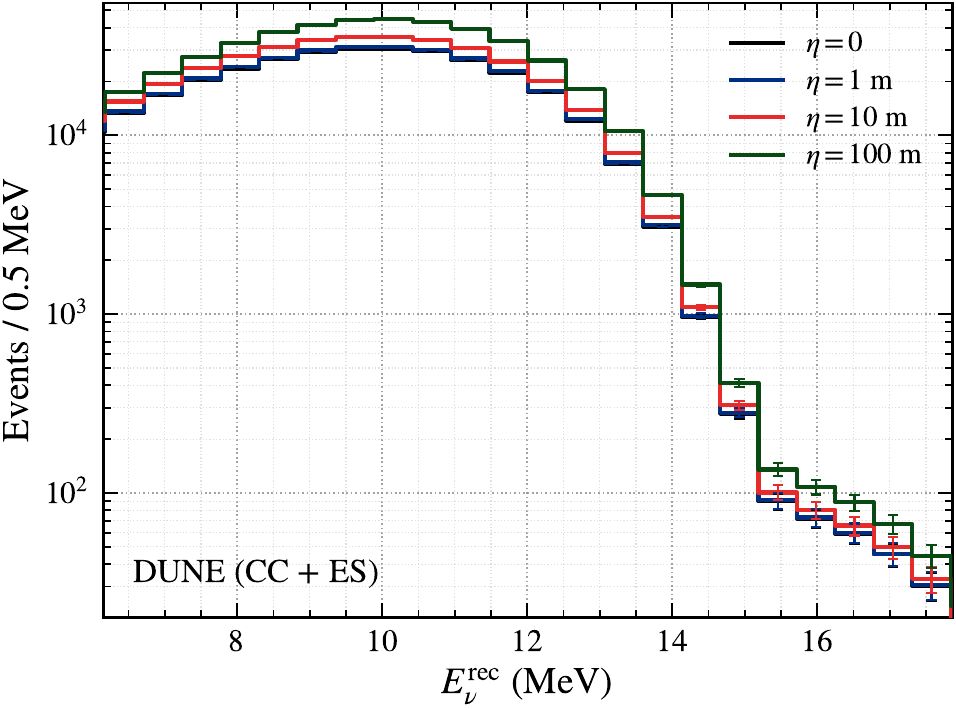}
	\caption{Simulated event rate for a 100 kt-yr DUNE detector, illustrating the effects of nonzero white-noise parameters $\eta = 0$, $1$, $10$ and $100$ m, as a function of reconstructed neutrino energy $E^{\rm rec}_\nu$.}
	\label{fig:dune}
\end{figure}
The LArTPC technology provides sensitivity to low-energy electrons and photons at the MeV scale~\cite{Acciarri:2018myr}. For the DUNE (FD), we require a minimum electron track length of $1.5$~cm, corresponding to a kinetic-energy threshold of about $2$~MeV, and apply the same threshold to photons. The reconstructed neutrino energy is obtained from the visible final-state particles, including the outgoing electron and de-excitation photons, with a minimum reconstructed energy of $5.25$~MeV set by the CC interaction threshold. We consider the detector energy resolution function as:
\begin{align}
\mathcal{R}_{\rm DUNE}\left(E_\nu, E^{\rm rec}_\nu\right) &= 0.1\sqrt{E_\nu}\,+\,0.02\,E_\nu,
\end{align}
following previous liquid-argon detector studies~\cite{Amoruso:2003sw,LArIAT:2019gdz,Castiglioni:2020tsu,Meighen-Berger:2024xbx}, and take an expected timing resolution of order $\sim10$~ns~\cite{Abi:2018dnh}.

In figure~\ref{fig:dune}, we simulated the event rate for an exposure of 100kt-yr of the DUNE (FD) detector, including the effects of solar density fluctuations. In this case, we sum both CC and ES neutrino event distributions to obtain the total neutrino event distribution. The relevant energy range is dominated by ${}^{8}\mathrm{B}$ and hep neutrinos, for which, as the fluctuation strength increases, the electron-neutrino flux arriving at Earth gets enhanced. Since the dominant detection channel is the CC interaction on ${}^{40}\mathrm{Ar}$, this enhancement is directly reflected in the predicted event yield. The additional contribution from neutrino-electron ES provides a subdominant component of the total spectrum. The statistics with the expected sensitivity are discussed in Sec.~\ref{sec:method}.

\subsection{DLS}
\label{sec:DLS}
The proposed one-kiloton-scale deuterated liquid scintillator (DLS) detector~\cite{Chauhan:2021snf} in India can enable MeV-scale neutrino observations, including supernova and solar neutrino detections. Here, we explore its physics potential to probe stochastic solar matter-density fluctuations and present a preliminary case study. We consider the detector framework from reference~\cite{Chauhan:2021snf}, originally developed for supernova neutrinos, and extend it to solar neutrinos here. 

\begin{figure}[t]
	\centering
	\includegraphics[width=\linewidth]{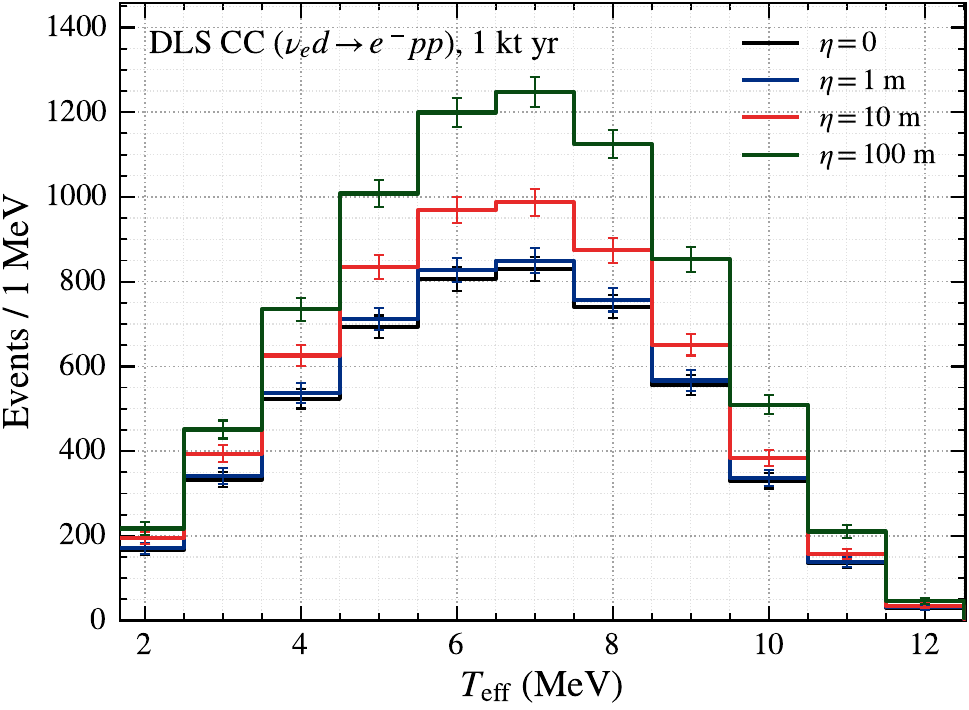}
	\caption{Estimated neutrino event rate for a 1 kt-yr exposure of DLS, shown as a function of reconstructed electron recoil energy $T_{\rm eff}$ (MeV) for four representative values of the white-noise parameter, $\eta=0,\,1,\,10$, and $100$ m.}
	\label{fig:dls}
\end{figure}

An idealized DLS detector may be represented schematically by the molecular composition $\mathrm{C}_n\mathrm{D}_{2n}$, with deuterons serving as neutrino targets and the organic carbon-based matrix providing the scintillating medium. Electron neutrinos can dissociate deuterons through the CC interactions, $\nu_e+d\to e^-+p+p$, with a threshold of 1.442 MeV, while all active neutrino flavors contribute through the NC channel, $\nu_\alpha+d\to\nu_\alpha+p+n$ ($\alpha=e,\mu,\tau$), with a threshold of 2.225 MeV. In CC interactions, the outgoing electron and two protons deposit their energy in the scintillator, producing prompt scintillation. Similarly, NC interactions produce a prompt scintillation signal from the recoil proton. At the same time, the released neutron can subsequently be captured after thermalization, providing a delayed coincidence signature that helps identify NC events and suppress backgrounds. 

Solar neutrinos with energies below the deuteron-breakup thresholds can still be detected through ES on the electrons in the scintillator molecules, $\nu_\alpha+e^-\to\nu_\alpha+e^-$. The recoil electron excites the scintillating medium, generating a detectable prompt signal. In particular, given the pp-neutrino endpoint energy of approximately $420$ keV, the maximum kinematically allowed electron recoil energy is approximately $261$ keV. Thus, a 200 keV electron recoil is accessible to neutrinos in the upper portion of the pp spectrum.

In our case study, we consider only the CC interactions of solar neutrinos with deuterium nuclei in the DLS detector. Similar to the detection principle employed by SNO, as discussed in Sec.~\ref{dect:sno}, this channel provides sensitivity to ${}^{8}\mathrm{B}$ and hep solar neutrinos through $\nu_e-d$ CC interactions. We consider an exposure of $1$ kt-yr and assume a detector energy resolution of $5\%$ at an outgoing electron kinetic energy of $1$ MeV. For simplicity, we further assume ideal background rejection, neglecting any residual background contamination. Under these assumptions, the detector response is described by a Gaussian energy-resolution function, given by
\begin{equation}
	\mathcal{R}_{\rm DLS}(T, T_{\rm eff}) = 0.05\,\sqrt{T},
\end{equation}
where $T$ and $T_{\rm eff}$ are on the MeV scale.

Along with electrons, the generated final-state proton can also deposit energy into the scintillator via ionization. However, at this preliminary stage, the total amount of scintillation light emitted due to proton propagation is assumed to be so small that it may not compete with the light output from electron recoils. Therefore, for simplicity, we consider the resolution function of the neutrino event rate as a function of recoiled electron kinetic energy.

Figure~\ref{fig:dls} shows an estimated CC neutrino event distribution as a function of reconstructed recoiled electron kinetic energy, for an exposure of 1kt-yr. This event distribution is binned with an energy bin width of $1$~MeV, for different values of the effective fluctuation parameter $\eta$. The modifications follow the same pattern as for SNO, as expected from a standard deuteron-based CC channel for the dominance of high-energy ${}^{8}\mathrm{B}$ neutrinos. This indicates that a 1 kt DLS detector can provide an independent probe for studies of stochastic solar density fluctuations, complementing existing and proposed solar-neutrino observatories.

\section{Methodology and Results}
\label{sec:method}
We consider six experimental configurations: SK-IV, SNO, Borexino, JUNO, DUNE, and DLS, each with its respective exposure, energy binning, and detection channels.

\subsection{Statistical Methodology}
\label{dect:sys}
To test the solar-density fluctuation hypothesis, we perform a Gaussian $\chi^2$ analysis for each detector. A frequentist approach is adopted to estimate the median sensitivity of each experimental configuration using an Asimov dataset, with the $\chi^2$ minimized over the systematic nuisance parameters. The Gaussian $\chi^2$ is defined as
\begin{align}
\chi^2(\eta) &=	\min_{{\xi_k}}\left[\sum_i \frac{(R_{\mathrm{test}}^{i}(\eta,\xi_k)-R_{\mathrm{true}}^i)^2}{R_{\mathrm{true}}^{i}} +\sum_k \xi_k^2\right],
\label{eq:chi2}
\end{align}
where $R_{\mathrm{test}}^{i}(\eta,\xi_k)$ and $R_{\mathrm{true}}^{i}$ denote the test (model-hypothesis) and true (null-hypothesis) event rates in the $i$-th reconstructed-energy bin, respectively. Here $\eta$ is an effective fluctuation parameter which has been defined as $\eta=\beta^2\tau$, which determines the strength of the damping term in the Redfield equation. Consequently, $\Delta\chi^2(\eta)$ quantifies the expected statistical distinguishability of a fluctuating matter profile from the no-fluctuation reference. 

The systematic uncertainties are incorporated using the pull-variable method~\cite{Fogli:2002pt}, with each nuisance parameter $\xi_k$ modifying the prediction as $R_{\mathrm{test}}^{i}(\eta,\xi_k)=\left(1+\sum_k \pi_i^k\xi_k\right) R_{\mathrm{test}}^{i}(\eta)$, where $\pi_i^k$ denotes the fractional response of the $i$th bin to the $k$th systematic uncertainty. The sensitivity to $\eta$ is obtained by minimizing the $\chi^2$ over the nuisance parameters, with $\sum_k\xi_k^2$ accounting for the corresponding systematic shifts. To account for the systematic uncertainties associated with the different experimental configurations (see Eq.~\eqref{eq:chi2}), we include the corresponding nuisance parameters in the pull-term $\chi^2$ analysis. 

For these phenomenological case studies, we consider three primary sources of systematic uncertainty: (i) the uncertainty in the total neutrino flux observed at the detector, (ii) the total cross-section uncertainty, and (iii) an overall normalization uncertainty. The systematic uncertainties adopted for SNO, SK-IV, Borexino, JUNO, DUNE and DLS, together with their relative fractional uncertainties and the corresponding signal or background contributions, are summarized in Table~\ref{tab:systematics}.

Each source is implemented as a fractional shift in the predicted event rate through the pull parameters $\xi_k$, with the $\chi^2$ minimized over these nuisance parameters. This treatment enables evaluation of the projected sensitivity to the solar-density fluctuation parameter $\eta$ while consistently incorporating detector-specific systematic uncertainties.

\begin{table}[!t]
\centering
  \footnotesize
   \setlength{\tabcolsep}{3.0pt}
	\renewcommand{\arraystretch}{1.15}
    \resizebox{\columnwidth}{!}{
	\begin{tabular}{l c c l c}
		\hline\hline
		Experiment & Flux & Obs. Ch. & Systematics (Type) & Uncertainty $\left(\pi^k \right)$ \\
		\hline
		\multirow{3}{*}{\shortstack{SK-IV\\($183$ kt-yr)}}
        & \multirow{3}{*}{${}^8B + hep$}
		& \multirow{3}{*}{ES}
		& Flux normalization             & $0.48~\%$ \\
		& & & Cross-section              & $0.50~\%$ \\
		& & & Overall                    & $1.10~\%$ \\
		\hline
		\multirow{3}{*}{\shortstack{SNO\\($1.1$ kt-yr)}}
        & \multirow{3}{*}{${}^8B + hep$}
		& \multirow{3}{*}{CC}
		& Flux normalization             & $7.30~\%$ \\
		& & & Cross-section              & $1.20~\%$ \\
		& & & Overall                    & $5.00~\%$ \\
		\hline
        \multirow{3}{*}{\shortstack{Borexino\\($92$ kt-days)}}
        & \multirow{3}{*}{$pp+{}^7Be$}
		& \multirow{3}{*}{ES}
		& Flux normalization             & $6.03~\%$ \\
		& & & Cross-section              & $0.50~\%$ \\
        & & & Overall                    & $8.68~\%$ \\
		\hline
		\multirow{3}{*}{\shortstack{JUNO\\($120$ kt-yr)}}
        & \multirow{3}{*}{$pp+{}^7Be$}
		& \multirow{3}{*}{ES}
		& Flux normalization             & $6.03~\%$ \\
		& & & Cross-section              & $0.50~\%$ \\
		& & & Background                 & $1.00~\%$ \\
		\hline
		\multirow{3}{*}{\shortstack{DUNE\\($100$ kt-yr)}}
        & \multirow{3}{*}{${}^8B + hep$}
		& \multirow{3}{*}{CC+ES}
		& Flux normalization             & $7.50~\%$ \\
		& & & total cross-section        & $3.00~\%$ \\
		& & & Overall                    & $5.00~\%$ \\
        \hline
		\multirow{3}{*}{\shortstack{DLS\\($1$ kt-yr)}}
        & \multirow{3}{*}{${}^8B + hep$}
		& \multirow{3}{*}{CC}
		& Flux normalization             & $7.30~\%$ \\
		& & & Cross-section              & $2.00~\%$ \\
		& & & Overall                    & $5.00~\%$ \\
		\hline\hline
	\end{tabular}
  }
\caption{Systematic uncertainties included as pull parameters in the $\chi^2$ analysis in equation~\eqref{eq:chi2}. The values of pull parameters are estimated based on the following references~\cite{Super-Kamiokande:2023jbt, SNO:2005oxr, Capozzi:2018dat, dune:2020ypp, Franklin2023, Borexino:2017rsf}.}
\label{tab:systematics}
\end{table}

For the low-energy neutrino detectors, Borexino and JUNO, we include the relevant background contributions. For Borexino, we account for the intrinsic $^{14}$C $\beta$-decay, $^{210}$Bi and $^{210}$Po backgrounds from the $^{210}$Pb decay chain, and $^{85}$Kr within the $200$--$800$~keV energy window. As JUNO has only recently begun operation, we adopt a conservative overall blind-background contribution of $\sim 1$\% of the observable neutrino event rate for the prospective sensitivity estimates.

To estimate the detector sensitivity, we subtract the contribution from statistical fluctuations in the signal, denoted by $\chi^2_0$, from the $\chi^2(\eta)$ values. The corresponding physics sensitivity is then defined in terms of $\Delta\chi^2$ as
\begin{align}
\Delta\chi^2 \left(\eta\right) &= \chi^2(\eta) - \chi^2_0\;.
\label{eq:dS}
\end{align}

We further employ global sensitivity calculations, assuming that the $\chi^2$ sensitivities of individual detectors are statistically independent and that the standard event-rate fluctuations are uncorrelated. Henceforth, under such an optimistic assumption, a global sensitivity towards the delta-correlated solar matter density fluctuation can be calculated as:
\begin{align}
    \Delta\chi^2_{\rm Global-1D}\left(\eta\right) & = \sum_{i\,=\,1}^6 \Delta\chi^2_i\left(\eta\right)\,,
    \label{eq:Glb}
\end{align}
where $i$ indicates the detector counting index, as six different neutrino detectors are involved: Borexino, SNO, SK-IV, JUNO, DUNE and DLS; however, in these case studies, we consider prospective Asimov datasets for all individual detectors, which implies the statistical fluctuations in the observed event rates are absent by construction itself; i.e. $\chi^2_0 = 0$.

\subsection{Result and Discussions}
\subsubsection*{Case-I: Solar density fluctuation onset at the solar core}
In what follows, we first assume that the solar density fluctuations originate deep inside the Sun, i.e.,  $r_0/R_\odot \to 0$. 
\begin{figure}[t]
	\centering
	\includegraphics[width=\columnwidth]{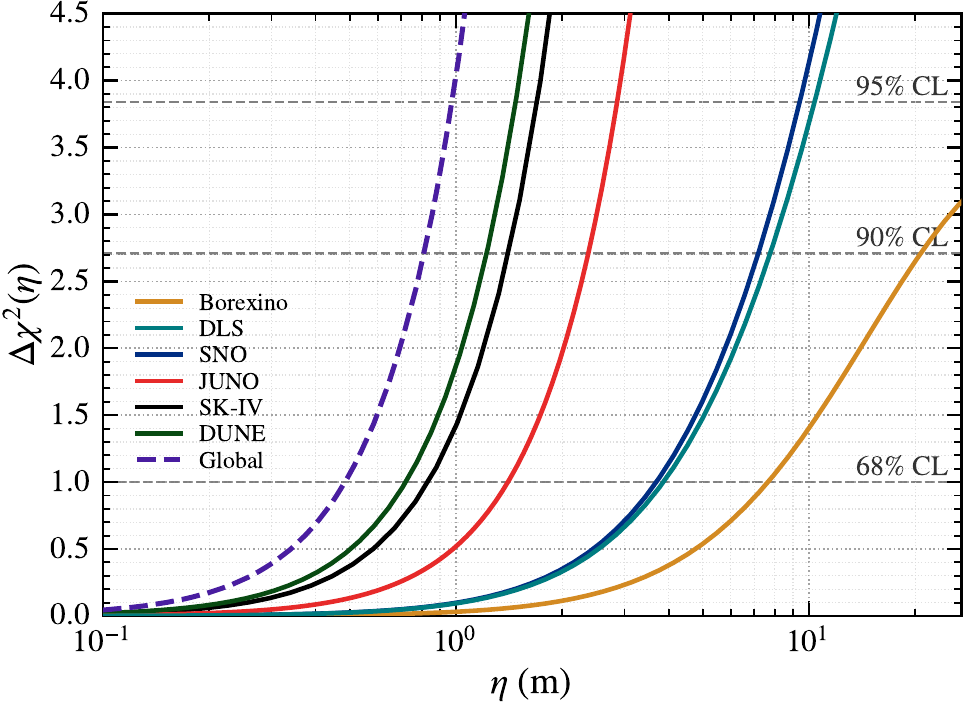}
	\caption{The $\Delta\chi^2 \left(\eta\right)$ values obtained for the solar-density fluctuation parameter $\eta$ from the Borexino, SNO, SK-IV, JUNO, DUNE, and DLS experimental configurations, shown by the solid lines. The dashed line represents the combined $\Delta\chi^2$ from the joint analysis of all six experiments.}
	\label{fig:Rslt}
\end{figure}
Figure~\ref{fig:Rslt} shows the sensitivities of all the experiments to solar-density fluctuations in terms of $\Delta\chi^2$ as a function of $\eta$.  
The colored solid lines show the individual detector sensitivities, while the dashed line represents the combined sensitivity obtained from the joint analysis of all six experiments. 

The individual $\Delta\chi^2$ profiles exhibit a monotonic increase with the fluctuation strength, reflecting the growing departure of the predicted event spectra from the $\eta = 0$ reference. Among the individual experiments, DUNE can provide the strongest projected sensitivity, followed by SK-IV, JUNO, SNO and DLS, with the corresponding 95\% C.L. upper limits of $\eta\lesssim 1.48$~m, $1.70$~m, $2.86$~m, $9.41$~m and $10.37$~m, respectively. The combined analysis further improves the sensitivity to $\eta\lesssim 0.97$~m. 

Borexino is the least sensitive to the delta-correlated solar matter density fluctuation, effectively saturating at $\Delta\chi^2\simeq 3.57$ for the corresponding value of $\eta\,\simeq\,60$ m. As discussed earlier, such a saturation arises from the asymptotic behavior of the survival probability. As the strength of the fluctuations increases, the neutrino evolution approaches the decoherent limit, $P\left(\nu_e \to \nu_e\right) \approx 0.5$, beyond which a further increase in $\eta$ produces only a negligible change in the predicted spectrum. Note that JUNO is also sensitive to the low-energy neutrino spectra; however, the statistics involved with JUNO are far larger than those associated with Borexino.

\begin{figure}[t!]
	\centering
	\includegraphics[width=\columnwidth]{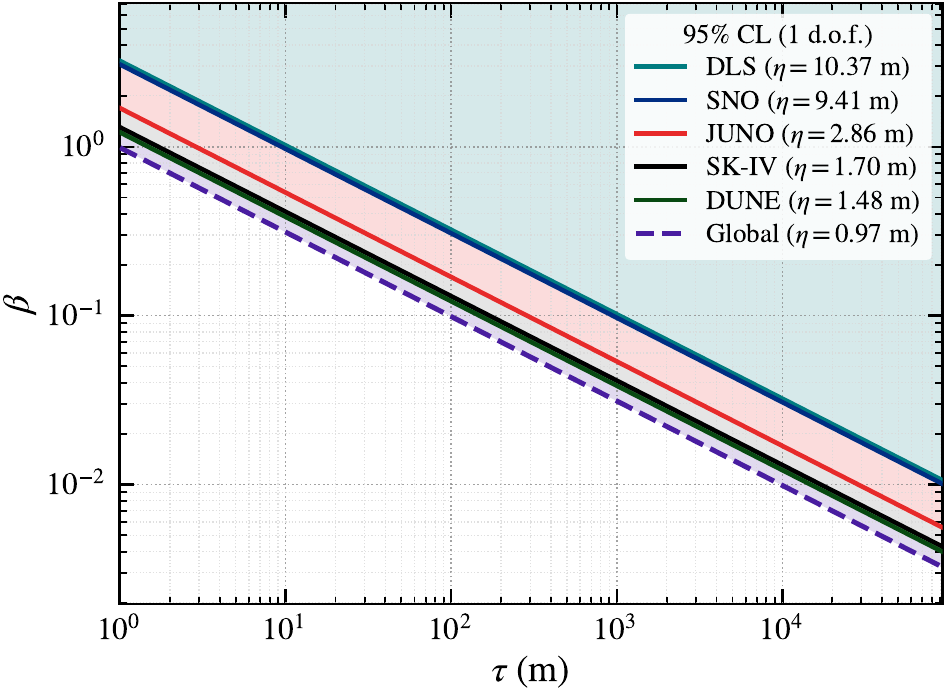}
	\caption{The constraint plot on the plane of correlation length ($\tau$) and amplitude of the fractional density fluctuations ($\beta$). The contours are obtained by translating the 95\% C.L. upper limits on $\eta$ derived from SNO, DLS, JUNO, SK-IV, and DUNE into the $(\tau,\beta)$ plane using $\eta=\beta^2\tau$. The shaded region denotes the excluded parameter space.}
	\label{fig:Rslt2}
\end{figure}

We further translate the constraints on $\eta$ into bounds on the fluctuation amplitude $\beta$ as a function of the correlation length $\tau$, using the relation $\eta=\beta^2\tau$, as illustrated in Fig.~\ref{fig:Rslt2}. Specifically, from the individual detector sensitivities and the combined global sensitivity, we obtain the corresponding upper bounds on $\beta$ at the 95\% confidence level as a function of $\tau$, expressed as
\begin{equation}
    \beta_{\rm upper}(\tau) =\sqrt{\frac{\eta_{\rm upper}}{\tau}}.
\end{equation}
Thus, the contours represent conditional upper bounds on $\beta$ for different values of the correlation length, $\tau$ (in m). In this representation, the results from Borexino have not been included because its $\Delta\chi^2$ profile does not reach the 95\% confidence level threshold.

\subsubsection*{Case-II: Solar density fluctuation onset as a free parameter}

Now, we consider a more realistic scenario, where we take into account the onset of fluctuation radius $(r_0/R_\odot)$ along with $\eta$. In this case, the fluctuations detected by neutrinos become onset-radius dependent. We proceed to estimate a global sensitivity towards the delta-correlated solar matter density fluctuations by assuming the Asimov-like datasets as:
\begin{align}
    \Delta\chi^2_{\rm Global-2D}\left(\eta,\; r_0/R_\odot\right) & = \sum_{i\,=\,1}^6 \Delta\chi^2_i\left(\eta,\; r_0/R_\odot\right).
    \label{eq:Glb2D}
\end{align}

\begin{figure}[t]
	\centering
	\includegraphics[width=\columnwidth]{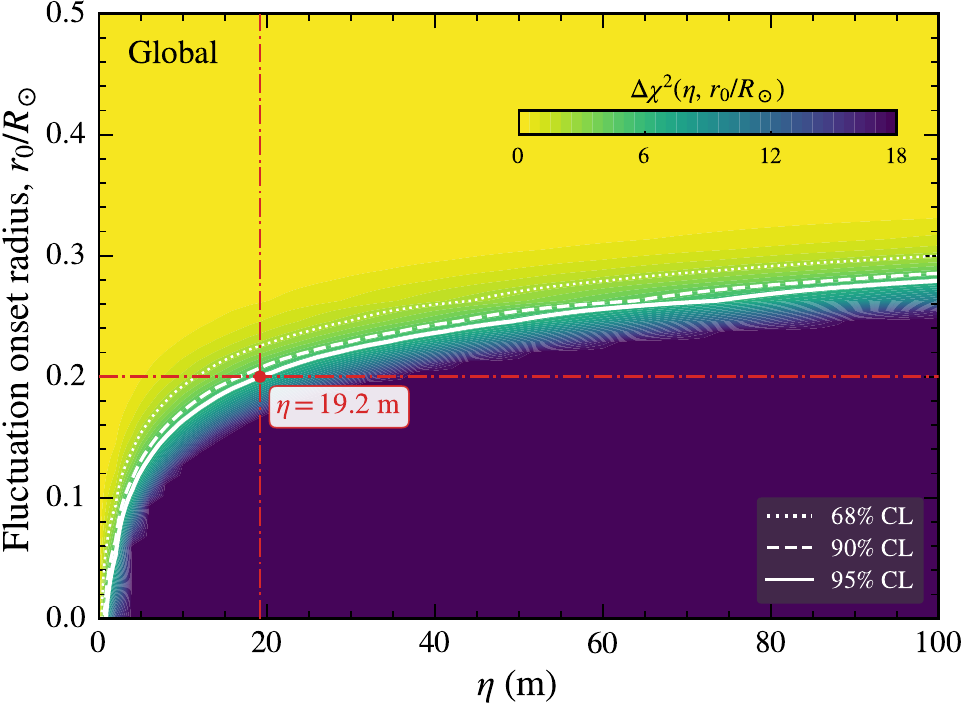}
	\caption{Contour plot of the global 2D $\Delta \chi^2_{\rm Global-2D}\left(\eta, r_0/R_\odot\right)$ as a function of the fluctuation strength $(\eta)$ on the x-axis) and the fluctuation onset radius $(r_0/R_\odot)$ on the y-axis. The colored-shaded region in the inset represents the $\Delta\chi^2$ sensitivities obtained from the joint analysis of all six solar-neutrino experiments. The red dashed lines indicate the 95\% CL contour point for $r_0 = 0.2 R_\odot $, which corresponds to $\eta = 19.2$ m.}
	\label{fig:2dchi2}
\end{figure}

Fig.\,\ref{fig:2dchi2} demonstrates the 2D sensitivity of the solar-density fluctuations as a function of $(r_0/R_\odot)$ and $\eta$. The values of $\eta$ are chosen from $0.1$ m to $100\,$m, keeping in mind that the fluctuation amplitude $\beta$ remains less than $\mathcal{O}(1)$. The onset radius is chosen to vary from the solar core ($r_0/R_\odot \to 0$) to half the solar radius ($r_0/R_\odot = 0.5$). The dotted, dashed, and solid white curves represent the contours corresponding to $\Delta\chi^2_{\rm Global-2D}\left(\eta,\; r_0/R_\odot\right)$ values with 2.30, 4.61, and 5.99, respectively, for 68\%, 90\%, and 95\% confidence levels with 2 degrees of freedom (2 d.o.f). The colour-shaded regions are obtained by calculating $\Delta\chi^2_{\rm Global-2D}\left(\eta,\; r_0/R_\odot\right)$ the mentioned range of $\eta$ and onset radius $r_0/R_\odot$ values.

In Fig.\,\ref{fig:2dchi2}, the approximately parabolic colored region identifies the parameter space in which solar-neutrino oscillation measurements are sensitive to both the onset radius and the strength of stochastic solar-density fluctuations. Conversely, the yellow region represents the parameter space where the effects of delta-correlated stochastic density fluctuations are largely unconstrained by solar-neutrino observations at Earth-based detectors. Notably, approximately one-third of the total solar mass is enclosed within the innermost $20\%$ of the solar radius. Consequently, for an onset radius of $r_0/R_\odot\approx 0.2$, the horizontal dash-dotted line intersects the $68\%$, $90\%$, and $95\%$ confidence-level contours at $\eta\approx 11.6\,\mathrm{m}$, $16.7\,\mathrm{m}$, and $19.2\,\mathrm{m}$, respectively. These values therefore represent the corresponding upper limits on the strength of solar-density fluctuations at the three confidence levels (2 d.o.f.).

\section{Conclusion}
\label{sec:concl}
In this work, we have investigated the impact of stochastic density fluctuations in the solar interior on neutrino flavor evolution and explored the prospects of constraining these 
effects through terrestrial solar-neutrino observatories. We model the electron-density perturbations as a delta-correlated Gaussian white-noise field and derive the ensemble-averaged evolution of the neutrino density matrix within the Redfield formalism. The resulting damping of flavor coherence modifies the standard MSW evolution, driving the 
electron-neutrino survival probability towards its completely decoherent limit, $P\left(\nu_e \to \nu_e\right)=0.5$. Consequently, the survival probability decreases at lower energies, where the standard 
MSW prediction lies above $0.5$, and increases at higher energies, where it lies below this value. The effect is most pronounced when fluctuations extend into the deep solar core, 
where the electron density, and hence the local damping strength, is largest.

To quantify the observational prospects, we have considered six detector configurations: SNO, SK-IV, Borexino, JUNO, DUNE, and DLS. We have simulated their expected event-rate distributions, incorporating the relevant detection channels, energy resolutions, backgrounds, and systematic uncertainties. For the benchmark scenario in which fluctuations extend throughout the solar interior, starting from the core, the projected $95\%$ C.L. sensitivities yield projected upper bounds of $\eta=9.41\,$m for SNO, $\eta=1.70\,$m for SK-IV, $\eta=2.86$ m for JUNO, $\eta=1.48$ m for DUNE, and $\eta=10.37$ m for DLS. This implies that for a correlation length of $\tau=1~\mathrm{km}$, these experiments can probe the amplitude of fluctuations $\beta= 0.094$ for SNO,  $\beta= 0.041$ for SK-IV,  $\beta= 0.054$ for JUNO,  $\beta= 0.038$ for DUNE, and  $\beta= 0.101$ for DLS. The bounds from Borexino are comparatively weaker since the results saturate at $\Delta \chi^2 = 3.57$. A combined analysis of the detector configurations improves the sensitivity to $\eta < 0.97$ m. For a correlation length of $\tau=1~\mathrm{km}$, this translates into an upper bound of $\beta < 0.031$. Our analysis significantly strengthens the constraints on solar density fluctuations compared with the earlier study of reference~\cite{Balantekin:2003qm}.

We have also examined a more general scenario in which the onset radius ($r_0/R_\odot$) of the fluctuations is allowed to vary. Since the effect of stochastic perturbations is weighted by the local electron-density profile, restricting the fluctuations to regions outside the solar core substantially weakens the sensitivity. For an illustrative onset radius 
$r_0=0.2R_\odot$, the sensitivity weakens considerably: for $\tau = 1$ km, the 95\% CL reach becomes $\beta = 0.345$ for SNO, $\beta = 0.142$ for SK-IV, $\beta = 0.24$ for JUNO, $\beta = 0.18$ for DUNE and $\beta = 0.307$ for DLS. The combined sensitivity in this scenario is $\beta = 0.123$. This demonstrates the importance of the radial extent of the fluctuating region in determining the observable impact on neutrino flavor conversion.

The constraints on $\beta$ depend on the assumed correlation length of the fluctuations, since neutrino evolution in the white-noise approximation depends on the combination $\beta^2\tau$. The sensitivities presented here should therefore be interpreted within the adopted stochastic description and the validity of its short-correlation-length approximation. Nevertheless, the results show the potential of precision solar-neutrino measurements to probe density perturbations in the radiative interior, complement conventional helioseismology, and provide an independent way to investigate otherwise difficult-to-access structures in the solar plasma.

\bigskip

\section*{Acknowledgements}
We thank the High-Performance Computing facilities (NSM-Param Rudra) at IIT Bombay, which have been used to perform the numerical simulations. We acknowledge useful discussions with Bhavesh Chauhan regarding the DLS experiment. SS thanks IIT Bombay for funding this project through the IPDF fellowship. MS acknowledges support from the Early Career Research Grant by Anusandhan National Research Foundation (project number ANRF/ECRG/2024/000522/PMS). The work of MS is supported by the Max-Planck-Gesellschaft through a Max Planck-Partnergroup.
\bibliographystyle{elsarticle-num}
\bibliography{NSSDFS}

\end{document}